\documentclass[conference]{IEEEtran}
\IEEEoverridecommandlockouts
\usepackage{cite}
\usepackage{amsmath,amssymb,amsfonts}
\usepackage{pifont}
\usepackage{booktabs}
\usepackage{graphicx}
\usepackage{textcomp}
\usepackage{xcolor}
\usepackage{url}
\usepackage{xspace}

\def\BibTeX{{\rm B\kern-.05em{\sc i\kern-.025em b}\kern-.08em
    T\kern-.1667em\lower.7ex\hbox{E}\kern-.125emX}}
\begin{document}
\bstctlcite{IEEEexample:BSTcontrol}

\newcommand{\solution}{Handoff\xspace}
\DeclareRobustCommand{\routenum}[1]{\ding{\numexpr171+#1\relax}}

\title{Co-Optimizing Compute and Network for Fast KV Cache Migration Across LLM Agents}

\author{%
\IEEEauthorblockN{Zixuan Chen\textsuperscript{1$\ast$}, Haiping Wang\textsuperscript{2}, Yuxin Qi\textsuperscript{1}, Zirui Wan\textsuperscript{1},
Hao Wang\textsuperscript{2}, Hao Mei\textsuperscript{2}}
\IEEEauthorblockA{\textsuperscript{1}Cloud Computing Research Institute, China Telecom \qquad \textsuperscript{2}Fudan University}
\thanks{$\ast$~Corresponding author: Zixuan Chen (zixuanchen@acm.org)}%
\thanks{Accepted to IEEE INFOCOM 2027, preview version only.}%
\thanks{© 2027 IEEE.  Personal use of this material is permitted.  Permission from IEEE must be obtained for all other uses, in any current or future media, including reprinting/republishing this material for advertising or promotional purposes, creating new collective works, for resale or redistribution to servers or lists, or reuse of any copyrighted component of this work in other works.}%
}

\maketitle

\begin{abstract}
Multi-agent large language model (LLM) services often share long contexts from one specialized model to another. Recomputing the receiver's key-value (KV) cache repeats prefix work, but existing state-of-the-art migration methods repair the cache only on the receiver and leave sender compute idle. We present \solution, which co-schedules sender compute, network transfer, and receiver compute to achieve high-performance KV cache migration. At each layer, \solution chooses direct KV reuse, sender-side projection, receiver-side projection, or receiver recomputation. Cache-Ready Operation Selection and Scheduling (CROSS) profiles unsafe choices, searches route assignments using measured costs, and validates complete plans end to end against a task-score gate. It returns the minimum-latency validated plan within the screened space under the profiled cost model. We implement \solution on vLLM and evaluate it on a two-node cluster with 16 A100-80GB GPUs using nine model pairs from 0.5B to 70B parameters and 10 to 400 Gbps links. At 100 Gbps, \solution reduces time to first token (TTFT) by up to 80.7\% relative to the state-of-the-art methods. Across 21 cases spanning seven model pairs and three datasets, \solution loses at most 2.1\% in absolute task score, while KV projection weights use at most 0.04\% of GPU memory.
\end{abstract}


\section{Introduction}

Large language models (LLMs) are increasingly used as the computational backbone of interactive applications, including code generation, image generation, machine translation, and data analysis~\cite{yao2022react,wu2023autogen,kim2024llm}. As these applications become more capable, they also become more resource-intensive: they process long contexts, holding large-scale key-value (KV) caches, invoke multiple tools, and operate under strict latency requirements. This creates substantial pressure on LLM serving infrastructure, especially during prefill, where processing long shared prefixes can dominate time-to-first-token (TTFT) and consume GPU and network resources~\cite{kwon2023efficient,zheng2024sglang,jin2024p,ai2025netjit}. Reducing redundant prefill computation is therefore critical for improving both serving latency and resource efficiency.

\begin{figure}[tp]
    \centering
    \includegraphics[width=\columnwidth]{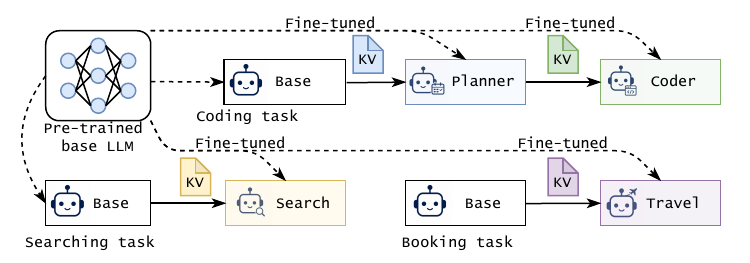}
    % \caption{Multi-agent LLM services commonly route requests among specialized models fine-tuned from a shared base.}
    \caption{A multi-agent LLM service routes requests among specialized models fine-tuned from a shared base.}
    \label{fig:background}
    \vspace{-0.1in}
\end{figure}

Collaborative LLM agents are becoming a common design pattern~\cite{wu2023autogen,zhang2026mtrouter}. As shown in Figure~\ref{fig:background}, modern agent systems often organize a user request as a workflow across multiple specialized agents rather than relying on a single monolithic model. For example, a general-purpose agent may first interpret the request, retrieve relevant documents, and construct tool outputs before handing the task to a coding, translation, or domain-specific reasoning agent.
These agents can be fine-tuned from the same base model to acquire specialized capabilities~\cite{wu2024dlora} and may share a large common context. However, the KV caches cannot be directly reused because of the different parameters.
As a result, when an upstream agent has already processed the shared prefix, a downstream agent may repeat much of the same prefill computation unless it can reuse the upstream agent's intermediate states.

Recent work has shown that cross-model KV cache reuse is possible even when models are not identical. Existing approaches generally fall into three categories. Identical-cache fine-tuning constrains a family of fine-tuned models to produce compatible KV representations, enabling direct cache reuse, as in ICaRus~\cite{woo2026icarus}. Learned cache translation trains an auxiliary model to convert KV states from one model to another, as in Cache-to-Cache~\cite{fu2026c2c}. Critical-layer recomputation identifies receiver-sensitive layers through profiling, recomputes those layers on the receiver, and reuses the remaining sender-produced KV cache, as in DroidSpeak~\cite{liu2026droidspeak}.
These techniques support reusing prefix computation across related agent models while accounting for inference quality.
% Together, these techniques show that prefix computation can be reused across related agent models while seeking to preserve inference quality.

However, efficient cross-agent KV reuse requires moving reusable states from the sender to the receiver, making KV migration unavoidable.
This migration is itself expensive.
Existing methods typically require the sender to transmit activation states, KV caches, or both to the receiver over the network. These payloads can be large, and the transfer lies on the migration critical path: the receiver cannot continue decoding until the required states are ready. Consequently, existing schemes cannot fully hide this transfer behind computation.
When bandwidth is limited, this transfer can dominate end-to-end migration latency and even make TTFT higher than full receiver recomputation.
% Under bandwidth-constrained settings, migration can dominate the end-to-end latency and may even increase TTFT, offsetting the expected benefit of avoiding receiver-side prefill.

To address this problem, we propose \textbf{\solution}, a system for efficient KV cache reuse across collaborative LLM agents. \solution is based on a key observation: during cross-agent KV cache migration, the sender can use retained hidden states to construct receiver-compatible KV states. \solution formulates migration as a coordinated execution problem across the sender GPU, network, and receiver GPU.
For each receiver layer, \solution may reuse the corresponding sender KV state, construct a projected KV state from a retained sender hidden state, or recompute the full receiver layer.
% For each receiver layer, \solution may reuse the sender KV, project a retained sender hidden state into the receiver's KV format, or recompute the full receiver layer. 
Projection may run on either the sender or the receiver. These construction and placement choices create multiple routes with different compute, communication, and quality trade-offs.

\solution realizes this idea through the Cache-Ready Operation Selection and Scheduling (\textbf{CROSS}) model for KV migration.
% CROSS separates the logical decision of how each receiver-layer KV state is constructed from the physical route used to produce it. 
CROSS separates the logical KV cache construction plan from the physical execution plan that schedules its operations.
It determines which layers reuse sender KV, which layers use projected KV, which layers are recomputed, where projection runs, and how operations are scheduled across the sender, network, and receiver. Because the generalized planning problem is strongly NP-hard, \solution performs offline planning for each model pair and resource regime. It first filters unsafe projected-KV choices using single-layer profiles, then uses measured costs to guide a branch-and-bound search that validates promising complete plans end to end. \solution executes the resulting compiled plan directly at runtime, avoiding expensive online optimization.

We make three contributions.

\begin{enumerate}
    \item We show that existing cross-model KV cache migration methods confine cache repair to the receiver and leave sender compute idle. \solution coordinates collaborative cache construction across the sender GPU, network, and receiver GPU, and introduces lightweight sender-side KV projection from retained hidden states as a schedulable route.

    \item We formulate CROSS as a quality-constrained optimization that coordinates KV cache construction choices with computation and communication scheduling for each model pair and resource regime. CROSS combines single-layer screening, cost-guided branch-and-bound, and end-to-end validation to find the minimum-latency validated plan within the screened space under the profiled cost model.

    \item We implement \solution on vLLM and evaluate it on a two-node cluster with 16 A100-80GB GPUs, nine model pairs from 0.5B to 70B parameters, and six bandwidth settings from 10 to 400\,Gbps. At 100\,Gbps, the measured TTFT reduction relative to full receiver recomputation ranges from 51.2\% to 86.7\%. Across all 21 quality cases, validated construction plans lose no more than 2.1\% in absolute task score relative to full recomputation. The KV projection weights use at most 0.04\% of provisioned GPU memory.
\end{enumerate}

% The rest of the paper is organized as follows.  \S~\ref{sec:background} introduces the background. \S~\ref{sec:observation} presents the observations that motivate \solution.  \S~\ref{sec:design} and \S~\ref{sec:implementation} describe the design and implementation.  \S~\ref{sec:evaluation} evaluates \solution.  \S~\ref{sec:related} and \S~\ref{sec:discussion} review related work and discuss the paper. \S~\ref{sec:conclusion} concludes the paper.

\section{Background}
\label{sec:background}

\subsection{KV Cache Transfer}

For an LLM with parameters $\theta$, let $x_{1:i}$ be the current token sequence, $E_\theta$ the prefill computation, and $D_\theta$ one decoding step. Suppressing layer indices, inference can be written as
\begin{equation}
\begin{aligned}
    C_{1:i}&=(K_{1:i},V_{1:i}) = E_\theta(x_{1:i}), \\
    p_\theta(x_{i+1}\mid x_{1:i}) &= D_\theta(x_i,C_{1:i}).
\end{aligned}
\label{eq:prefill-decode}
\end{equation}
Prefill materializes the KV cache $C_{1:i}$ for the input prefix, after which decode reuses the cache and appends the state of each generated token. We use \emph{layer KV state} to mean the key and value tensors for the migrated prefix at one transformer layer.

For repeated execution of the same model $\theta$, the KV cache produced for an identical prefix $x_{1:i}$ is directly reusable. vLLM manages KV state in non-contiguous blocks and supports shared-prefix reuse~\cite{kwon2023efficient}, while SGLang's RadixAttention indexes prefixes for matching, reuse, and cache-aware scheduling~\cite{zheng2024sglang}. Disaggregated systems also move KV state across workers~\cite{zhong2024distserve,agarwal2026symphony}: Mooncake organizes serving around distributed KV storage~\cite{qin2024mooncake}, and P/D-Serve transfers KV state between separated prefill and decode instances~\cite{jin2024p}. Most of these mechanisms support KV reuse or transfer only between instances of the same model, where the cached state is directly compatible with the consumer.

In a multi-turn LLM application, a router may move a request from one specialized or fine-tuned model to another while preserving the accumulated interaction history~\cite{zhang2026mtrouter}. We call the model that has already processed this token prefix the \emph{sender} and the next model the \emph{receiver}. The sender has $C^S_{1:i}=E_{\theta_S}(x_{1:i})$, whereas the receiver requires $C^R_{1:i}=E_{\theta_R}(x_{1:i})$. Although both models receive the same token prefix, equal cache shapes do not imply compatibility. Fine-tuning can change the hidden trajectory, normalization parameters, and KV projection weights that produce each layer's KV state. Directly reusing sender state can change receiver behavior~\cite{liu2026droidspeak}.

The most direct solution is \emph{full recomputation}: the receiver replays the prefix through every layer to construct its native KV cache. Although this is equivalent to ordinary receiver prefill, it discards all sender-side prefix computation, delays the first new token, and becomes more expensive as the interaction history grows. Cross-model KV cache migration seeks to remove this repeated prefix work from the receiver's critical path~\cite{vaswani2017attention,kwon2023efficient}.

\begin{figure}[tp]
    \centering
    \includegraphics[width=\columnwidth]{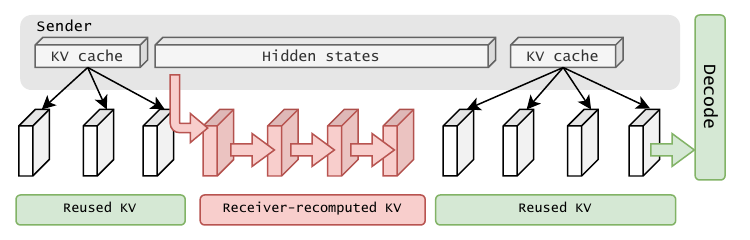}
    \caption{DroidSpeak reuses non-critical sender layer KV states and recomputes profiled critical groups on the receiver.}
    \vspace{-0.1in}
    \label{fig:motivation:droidspeak}
\end{figure}

\subsection{KV Cache Migration}

Existing cross-model KV cache migration methods can be divided into two categories according to whether they require model-side changes. The first category modifies fine-tuning or adds learned conversion modules. ICaRus freezes a shared cache-producing logical encoder and trains task-specific logical decoders, making caches identical by construction. It must therefore be incorporated during fine-tuning~\cite{woo2026icarus}. Cache-to-Cache keeps the LLM weights frozen but trains source-projection and receiver-fusion modules for each model pair. Its published setup uses 500K samples, and its online path still constructs both models' state and executes cache fusion~\cite{fu2026c2c}. Both approaches require upfront preparation or additional model components, which complicates low-overhead deployment.

The second category leaves existing models unchanged. CacheBlend, although designed for cached RAG fusion rather than cross-model migration, selectively recomputes the KV state of a subset of tokens and overlaps this work with cache loading~\cite{yao2025cacheblend}. DroidSpeak first measures layer sensitivity, then profiles complete contiguous recomputation configurations rather than composing the single-layer results. As shown in Figure~\ref{fig:motivation:droidspeak}, it reuses sender-produced layer KV states outside the chosen group and recomputes the group on the receiver from a transferred hidden-state boundary. This restriction keeps profiling quadratic in the number of layers and limits where receiver recomputation can begin. DroidSpeak also pipelines receiver recomputation with remote state loading~\cite{liu2026droidspeak}. It requires no model retraining, but its published online action set contains no operation that constructs receiver-compatible layer KV states on the sender.

\solution keeps the existing models unchanged and integrates sender computation, network transfer, and receiver computation into one schedule domain. \solution chooses where each receiver KV state is produced and orders the operations to minimize the critical path under current resource conditions.

%\S~\ref{sec:observation} examines when sender KV projection is practical.

\section{Observation and Insight}
\label{sec:observation}

\subsection{Observation 1: Receiver-Centric Migration Does Not Use Sender
Compute}
\label{sec:observation:sender-participation}

Existing state-of-the-art KV-cache migration designs generally optimize what to transfer or recompute on the receiver without treating sender compute as a schedulable migration resource. DroidSpeak, for example, transfers reusable layer KV states and a boundary hidden state, then executes every profiled repair layer on the receiver~\cite{liu2026droidspeak}. This design overlaps state transfer with receiver recomputation, but it does not allow the sender to perform repair.

\begin{figure}[tp]
    \centering
    \includegraphics[width=0.7\columnwidth]{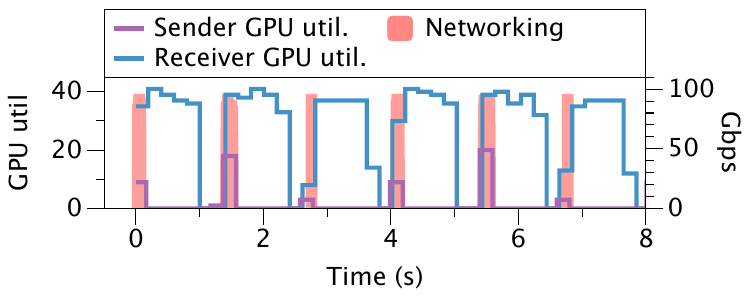}
    \caption{GPU utilization and network activity during six migrations at 100\,Gbps with DroidSpeak.}
    \vspace{-0.1in}
    \label{fig:observation:sender-participation}
\end{figure}

We measure this behavior for a Qwen2.5-0.5B sender and a Qwen2.5-0.5B-Instruct receiver connected through a 100-Gbps link with ConnectX-6 network interface card. Both services use continuous batching~\cite{yu2022orca} with a batch size of 64. We execute six consecutive KV cache migrations with DroidSpeak on one uninterrupted serving timeline and sample the sender and receiver GPU utilization together with the transfer intervals. Figure~\ref{fig:observation:sender-participation} shows that DroidSpeak performs all repair on the receiver. This leaves room to accelerate migration by allowing the sender to produce projected KV states.

\solution treats sender KV projection as an optional migration operation. The next two observations examine its resource cost and its effect on output quality.

\subsection{Observation 2: Sender KV Projection Is Lightweight}
\label{sec:observation:sender-construction}

\begin{figure}[tp]
    \centering
    \includegraphics[width=\columnwidth]{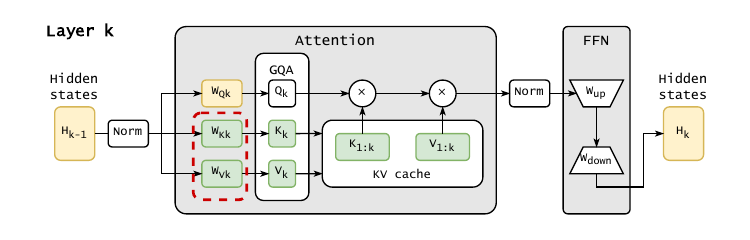}
    \caption{Schematic of a typical LLM layer. The red dashed box highlights the weight matrices required by the sender projection module.}
    \vspace{-0.1in}
    \label{fig:observation:sender-construction}
\end{figure}

Sender KV projection is lightweight because it requires only a small fraction of each receiver layer's parameters. As Figure~\ref{fig:observation:sender-construction} shows, the red dashed box marks the receiver's projection weights. The remaining receiver-layer parameters, including the feed-forward network (FFN)~\cite{vaswani2017attention}, are not stored or executed on the sender.

This reduction is common across model architectures, although its exact magnitude is model-specific. Across four grouped-query attention (GQA) models~\cite{ainslie2023gqa}, one KV projection module accounts for 1.55\%--4.35\% of a full decoder layer's parameter storage. The OLMo2 model uses multi-head attention (MHA)~\cite{vaswani2017attention}. Its module is wider at 16.58\%, which remains less than one fifth of a full layer. On an A100 GPU, projecting four layers over a 512-token prefix takes 0.98--2.16\,ms across five GQA and MHA model pairs. A separate audit of 127 model configurations, including mixture-of-experts (MoE) and multi-head latent attention (MLA) models~\cite{liu2024deepseek}, as well as hybrid-attention models, finds that storing up to 16 KV projection modules uses a median of about 0.77\% of checkpoint storage and at most 9.04\%.

For each receiver layer $k$ selected for projection, the sender retains one compatible hidden-state tensor $H^S_{k-1}$ and one corresponding KV projection module. A plan that projects $m$ layers therefore stores $m$ projection weight modules across requests and retains $m$ hidden-state tensors only until migration completes. At the operator level, this information is sufficient to construct the projected layer-$k$ KV state. The remaining question is whether KV cache constructed from sender-produced hidden states preserves the receiver's task accuracy. Observation~3 addresses this question through offline profiling.

\subsection{Observation 3: Sender KV Projection Has High Quality}
\label{sec:observation:sender-projection-quality}

\begin{figure}[tp]
    \centering
    \includegraphics[width=\columnwidth]{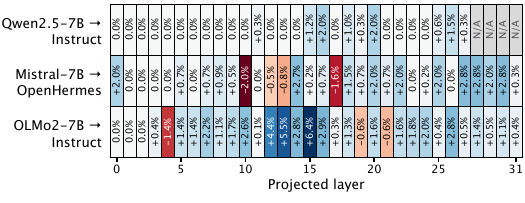}
    \caption{Single-layer receiver-attention projection sensitivity on HotpotQA for multiple 7B model pairs.}
    \vspace{-0.1in}
    \label{fig:observation:sender-projection-quality}
\end{figure}

Fine-tuning can alter hidden-state representations, so applying the receiver's KV projection to a sender hidden state does not necessarily preserve receiver quality. DroidSpeak tests direct reuse by replacing one native receiver-layer KV state with the sender's existing KV state. \solution tests a distinct perturbation: it applies that receiver layer's KV projection to the preceding sender hidden state and replaces the native cache with the resulting projected KV state.

We perform this single-layer substitution offline for each model pair and receiver layer, keeping all other layers native. Figure~\ref{fig:observation:sender-projection-quality} reports the mean signed F1-score change in percentage points relative to full receiver computation, averaged over 200 HotpotQA~\cite{yang2018hotpotqa} contexts. The experiment isolates the quality effect of this projection and identifies layers where the projected-KV route is locally unsafe.

\solution uses single-layer results only to screen primitive routes and validates each complete construction plan end to end. Execution plans may share a validation record only if they preserve both the construction plan and numerical protocol. Changes to precision, kernels, or arithmetic require revalidation.

Together, these observations show that sender KV projection is a lightweight, profile-gated operation that expands where projected KV states can be produced. KV cache construction should be treated as a resource-aware placement decision rather than a receiver-only repair step.

\begingroup
\setlength{\fboxsep}{5pt}
\begin{center}
\fcolorbox{black}{gray!10}{%
\parbox{0.91\columnwidth}{%
\raggedright
\textbf{Key insight}\par\smallskip
Cross-model KV cache migration should co-optimize compute and network across the sender GPU, network, and receiver GPU within a single scheduling domain.
% Cross-model KV cache migration should choose where each receiver KV state is produced based on sender load, receiver load, and network bandwidth.
% Sender KV projection is a profile-gated migration operation.  Offline profiling determines which projections meet the task-quality gate.  CROSS then schedules admitted projections with transfer and receiver computation as sender load, receiver load, and network bandwidth change.
}}
\end{center}
\endgroup

\section{Design}
\label{sec:design}

\begin{figure}[tp]
    \centering
    \includegraphics[width=\columnwidth]{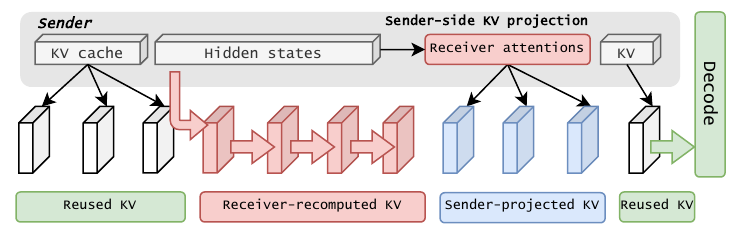}
    \caption{An example plan combining direct KV reuse, KV projection, and continuous full-layer recomputation.}
    \vspace{-0.1in}
    \label{fig:motivation:handoff}
\end{figure}

\subsection{Overview}
\label{sec:design:overview}

\solution coordinates migration work across the sender GPU, network, and receiver GPU to minimize KV cache migration latency. It separates how each receiver layer's KV state is constructed from where and when the corresponding operations run. A logical KV cache construction plan specifies direct reuse, sender-projected KV, receiver-projected KV, or continuous full-layer recomputation for each layer. The execution plan binds the required operations and schedules them. Figure~\ref{fig:motivation:handoff} shows one execution plan that mixes these choices across layers.

Offline, single-layer profiling filters locally unsafe choices and measures route costs. CROSS searches the remaining space and validates promising complete construction plans end to end. \solution compiles an execution plan only after its construction plan passes validation for each model pair and resource regime. \solution targets structured multi-agent workflows where the intended receiver is known before sender prefill, so the controller retains the hidden states and projection modules needed by the eligible plans. For dynamic routing among a finite set of candidate receivers, \solution could retain the union of their required hidden states and modules at additional sender memory cost. During migration, it maps observed sender load, receiver load, and bandwidth to a profiled regime and executes the corresponding plan. Plan search and quality profiling remain off the request path.

\subsection{Migration Routes and Primitive Operations}
\label{sec:design:operations}

\begin{figure}[tp]
    \centering
    \includegraphics[width=\columnwidth]{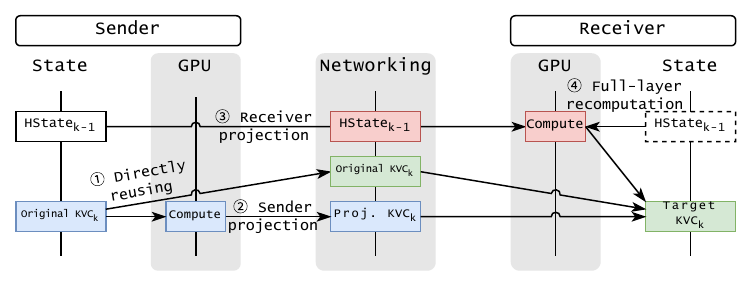}
    \caption{Four routes: \routenum{1} direct reuse ($\mathsf{DR}$), \routenum{2} sender-side projection ($\mathsf{SP}$), \routenum{3} receiver-side projection ($\mathsf{RP}$), and \routenum{4} continuous full-layer recomputation ($\mathsf{CR}$). Routes \routenum{2} and \routenum{3} can produce the same projected KV state under a matching numerical protocol, but remain distinct construction routes. The $\mathsf{CR}$ needs to produce the receiver hidden state required by the next layer.}
    \vspace{-0.1in}
    \label{fig:design:handoff}
\end{figure}

For an $L$-layer receiver and layer $k$, let $C^S_k$ and $H^S_{k-1}$ denote the sender's layer KV state and hidden state entering the layer, respectively. Let $C^R_k$ and $H^R_k$ denote the receiver's target KV state and hidden state leaving the layer. Figure~\ref{fig:design:handoff} shows four distinct construction routes. $\mathsf{S}$, $\mathsf{N}$, and $\mathsf{R}$ denote operations assigned to the sender GPU, network, and receiver GPU, respectively. The route vector is
\begin{equation}
  \rho=(a_1,\ldots,a_L),\qquad
  a_k\in\{\mathsf{DR},\mathsf{SP},\mathsf{RP},\mathsf{CR}\},
  \label{eq:route-configuration}
\end{equation}
so $a_k$ explicitly distinguishes sender-side projection from receiver-side projection. The two routes remain separate choices in $\rho$ due to distinct resources and numerical executions, even when producing the same projected KV state.

\noindent\textbf{\mbox{Route~\routenum{1}}: Direct KV reuse ($\mathsf{DR}$).} For $a_k=\mathsf{DR}$, \solution transfers $C^S_k$ without migration computation. The primitive screen admits this choice only when sender provenance is safe for the model pair and layer.

\noindent\textbf{\mbox{Route~\routenum{2}}: sender-side KV projection ($\mathsf{SP}$).} For $a_k=\mathsf{SP}$, the sender applies the receiver's layer-$k$ KV projection to $H^S_{k-1}$ and transfers the resulting projected KV state. This route uses sender compute and sends a KV payload.

\noindent\textbf{\mbox{Route~\routenum{3}}: receiver-side KV projection ($\mathsf{RP}$).} For $a_k=\mathsf{RP}$, \solution transfers $H^S_{k-1}$ and the receiver applies its layer-$k$ KV projection locally. This route uses receiver compute and sends a hidden-state payload. Under matching receiver projection weights, dtype, kernels, and numerical protocol, $\mathsf{SP}$ and $\mathsf{RP}$ can produce the same receiver KV state $C^R_k$ without $H^R_k$. They remain distinct route choices and require separate validation records for the complete construction plan.

\noindent\textbf{\mbox{Route~\routenum{4}}: Continuous full-layer recomputation ($\mathsf{CR}$).} For $a_k=\mathsf{CR}$, the receiver executes the complete layer and produces both $C^R_k$ and $H^R_k$. Consecutive $\mathsf{CR}$ choices form a receiver-hidden-state chain. Let $\chi_k=\mathbf 1[a_k=\mathsf{CR}]$ and let
\begin{equation}
  b_1=\chi_1,\quad b_k=\max(0,\chi_k-\chi_{k-1}),\quad
  {\textstyle\sum_{k=1}^{L}}b_k\le K_{\mathrm{seg}}.
  \label{eq:full-segments}
\end{equation}
Each $b_k=1$ starts a full-layer segment. Layer~1 starts from the receiver embedding, while a later segment starts from a retained and transferred $H^S_{k-1}$ and propagates $H^R$ internally. Reuse or projection breaks the chain. Thus $K_{\mathrm{seg}}=1$ permits one contiguous continuation interval, while larger values permit multiple recomputation segments.
Across the evaluated models, profiling found that allowing at most two segments balances quality and latency. We therefore use $K_{\mathrm{seg}}=2$ for every model except Qwen2.5-0.5B, for which one segment is sufficient and we use $K_{\mathrm{seg}}=1$.

Single-layer profiles screen the $\mathsf{DR}$, $\mathsf{SP}$, and $\mathsf{RP}$ routes and measure their costs. They may also guide the segment budget, but only an end-to-end test of $\rho$ validates the complete provenance composition. CROSS next chooses a validated construction plan and optimizes its execution plan.

\begin{figure}[tp]
    \centering
    \includegraphics[width=\columnwidth]{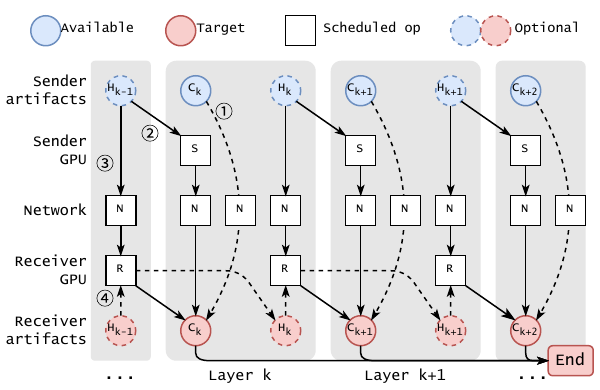}
    \caption{CROSS operation graph. OR choices select distinct \routenum{1} $\mathsf{DR}$, \routenum{2} $\mathsf{SP}$, \routenum{3} $\mathsf{RP}$, and \routenum{4} $\mathsf{CR}$ producers. The receiver-ready sink (End) forms an AND dependency over all target layer KV states.}
    \vspace{-0.1in}
    \label{fig:design:handoff_modeling}
\end{figure}

\subsection{Quality-Validated CROSS Model}
\label{sec:design:model}

\noindent\textbf{Notation contract.}
A CROSS instance is indexed by model pair $m$ and resource regime $\eta$ over $L$ receiver layers. The route vector $\rho=(a_1,\ldots,a_L)$ uses the four choices in Equation~\eqref{eq:route-configuration}, while $\pi\in\mathcal E_\eta(\rho)$ denotes a physical execution plan. For a primitive $o$, the tuple $(I_o,O_o,d_o^\eta,r_o,\gamma_o)$ gives its inputs, outputs, profiled duration, assigned resource, and route. The plan directed acyclic graph (DAG) is $G_\pi=(X_\pi\cup\{z\},E_\pi)$, where $z$ is the receiver-ready sink, $\tau_\pi(o)$ is the completion time of $o$, and $T_{\mathrm{prefix}}(\pi)=\tau_\pi(z)$. The target cache set is $\mathcal C^R=\{C^R_1,\ldots,C^R_L\}$. $Q_{\mathrm{full}}$ and $Q_\rho$ are the Full-recompute and route-vector task scores, and $\mathsf{VR}_\rho$ is the complete-plan validation record. $B_S$ is the sender memory budget, and $M_H(\ell)$, $M_{\mathrm{proj}}(k)$, and $M_{\mathrm{buf}}^{\max}(\pi)$ denote hidden-state, projection-module, and peak temporary memory.

\noindent\textbf{Planning scope.} CROSS treats the sender GPU, network, and receiver GPU as unary resources $S$, $N$, and $R$. Operations are non-preemptive but may overlap across resources. Profiles account for tensor parallelism and background load.

\noindent\textbf{Complete validity.} Single-layer profiles first define the screened space $\Omega_{\mathrm{screen}}$. CROSS then validates each proposed $\rho$ end to end:
\begin{equation}
  \begin{aligned}
  V(\rho)
    &=\mathsf{Profile}(\rho;D_{\mathrm{prof}},\nu,\epsilon)
      \in\{0,1\},\\
  \Omega_{\mathrm{valid}}
    &=\{\rho\in\Omega_{\mathrm{screen}}:V(\rho)=1\}.
  \end{aligned}
  \label{eq:configuration-validity}
\end{equation}
$D_{\mathrm{prof}}$, $\nu$, and $\epsilon$ denote the profiling data, numerical protocol, and quality gate. The validator uses task-native percentage scores with $\epsilon=2\%$ and accepts $\rho$ when $Q_{\mathrm{full}}-Q_\rho\le\epsilon$. For each accepted $\rho$, the validator stores the profiling conditions and scores in a validation record $\mathsf{VR}_\rho$. CROSS validates the full plan because per-layer results do not compose.

\noindent\textbf{Execution plan.} $\mathcal E_\eta(\rho)$ contains the execution plans that realize $\rho$. Artifact identities encode tensor type, layer, location, and provenance; each operation's route label $\gamma_o$ must match $\rho$.

Figure~\ref{fig:design:handoff_modeling} shows the AND/OR graph. Its zero-duration sink $z$ requires every target KV state in $\mathcal C^R$, and the all-recompute chain remains available.

An execution plan $\pi\in\mathcal E_\eta(\rho)$ selects operations $X_\pi$, binds each non-initial input to a producer, and orders each resource. The resulting producer and resource-order edges form $G_\pi=(X_\pi\cup\{z\},E_\pi)$. The plan is feasible if $G_\pi$ is acyclic, its producers implement $\rho$, Eq.~\eqref{eq:full-segments} holds, and sender memory satisfies
\begin{equation}
  {\textstyle\sum_{\ell\in\mathcal H_\pi}}M_H(\ell)
  +{\textstyle\sum_{k\in\mathcal L_{\mathrm{SP}}(\pi)}}M_{\mathrm{proj}}(k)
  +M_{\mathrm{buf}}^{\max}(\pi)\le B_S.
  \label{eq:cross-memory}
\end{equation}

Here, $\mathcal H_\pi$, $\mathcal L_{\mathrm{SP}}(\pi)$, and $M_{\mathrm{buf}}^{\max}$ denote retained hidden states, sender-projected layers, and peak temporary memory. For a tensor-parallel sender, CROSS checks Eq.~\eqref{eq:cross-memory} per worker using shard-local costs and budgets.

For a fixed $\rho$, let $T_{\mathrm{prefix}}(\pi)=\tau_\pi(z)$ and $F_\eta(\rho)=\min_{\pi\in\mathcal E_\eta(\rho)}T_{\mathrm{prefix}}(\pi)$. CROSS solves
\begin{equation}
  {\textstyle\min_{\rho\in\Omega_{\mathrm{valid}}}}F_\eta(\rho).
  \label{eq:cross-valid-objective}
\end{equation}
Let $C^\star$ denote the minimum in Equation~\eqref{eq:cross-valid-objective}. Under a fixed numerical protocol $\nu$, plans realizing the same $\rho$ share $\mathsf{VR}_\rho$; reordering operations can change latency without altering tensors. Switching between $\mathsf{SP}$ and $\mathsf{RP}$ or changing precision, kernels, or arithmetic requires a new validation record.

\subsection{Solving CROSS}
\label{sec:design:optimization}

\noindent\textbf{Fixed-plan evaluation.} For a feasible plan $\pi$, let $\operatorname{Pred}_\pi(o)$ denote the artifact and resource predecessors of operation $o$. The earliest completion times are
\begin{equation}
  \tau_\pi(o)=d_o^\eta+
    {\textstyle\max_{p\in\operatorname{Pred}_\pi(o)}}\tau_\pi(p),
  \qquad C(\pi)=\tau_\pi(z),
  \label{eq:cross-fixed-plan}
\end{equation}
With $d_z^\eta=0$, scheduling each operation as soon as its last predecessor completes attains this bound. A topological pass computes the exact makespan in $O(|X_\pi|+|E_\pi|)$ time.

\noindent\textbf{Strong NP-hardness.} Generalized CROSS is strongly NP-hard by a reduction from three-machine Job Shop~\cite{garey1976complexity}. The reduction maps the three machines to $S$, $N$, and $R$, represents job order with artifact dependencies, fixes all producers, and removes the memory limit. It preserves deadline feasibility. This result applies to the general formulation and does not imply that every layer-structured instance is hard.

\noindent\textbf{Generate, validate, and update.} Equation~\eqref{eq:configuration-validity} is an expensive oracle, so CROSS invokes it from an anytime branch-and-bound search. Full recomputation provides the initial validated incumbent $U$. $\mathcal Q$ holds open states, and $\mathcal B$ holds rejected construction plans. CROSS expands the state with the lowest $L(q)$ and validates only complete candidates $(\rho_t,\pi_t)$ faster than $U$. If a candidate already has a matching validation record, CROSS reuses the recorded result. Otherwise, it executes $\pi_t$ end to end and stores a validation record if $\rho_t$ passes. A validated candidate lowers $U$. If validation fails, CROSS adds $\rho_t$ to $\mathcal B$. With one-hot choice variables $z_{k,a}$ for $a\in\{\mathsf{DR},\mathsf{SP},\mathsf{RP},\mathsf{CR}\}$, it also imposes
\begin{equation}
  {\textstyle\sum_{k=1}^{L}} z_{k,a_k^t}\le L-1.
  \label{eq:cross-no-good}
\end{equation}
Under the fixed protocol $\nu$, this cut removes the rejected construction plan and every execution plan that realizes it.

\noindent\textbf{Branch-and-bound search.} Each state $q$ fixes part of $\rho$, along with producer bindings and resource orders. These choices determine mandatory operations $X_q$ and a partial DAG $G_q$. CROSS branches on any unresolved producer, route, binding, or resource conflict and discards infeasible states. It uses the following admissible lower bound:
\begin{equation}
L(q)=\max\bigl(
\operatorname{LP}(G_q),\,
{\textstyle\max_r\sum_{o\in X_q,\,r_o=r}}d_o^\eta,\,
A(q)
\bigr).
\label{eq:cross-lower-bound}
\end{equation}
Here $\operatorname{LP}(G_q)$ is the longest mandatory path in the partial DAG. Each term lower-bounds completion time. The first two capture the mandatory critical path and assigned unary-resource work. To compute $A(q)$, CROSS chooses the remaining producers independently and ignores queues. CROSS prunes any state with $L(q)\ge U$. The remaining branches cover every per-layer route assignment, producer binding, and resource order in the screened space.

\noindent\textbf{Termination and optimality.} Let $L_{\mathcal Q}=\min_{q\in\mathcal Q}L(q)$, where $\min\emptyset=+\infty$, and let $L_F=\min(U,L_{\mathcal Q})$. Any unresolved plan extends a state in $\mathcal Q$ and therefore has latency at least $L_{\mathcal Q}$. Every completed plan has either failed validation or been accounted for in $U$. Hence, under the fixed protocol $\nu$ and within $\Omega_{\mathrm{screen}}$,
\begin{equation}
  L_F\le C^\star\le U,\qquad
  \mathrm{gap}=(U-L_F)/U
\label{eq:cross-gap}
\end{equation}
at any early stop. If $\mathcal Q$ is empty or $L_{\mathcal Q}\ge U$, the gap is zero and the incumbent is optimal within $\Omega_{\mathrm{screen}}$ under the profiled costs $d_o^\eta$. Otherwise, the incumbent remains validated while CROSS searches for a faster plan.

% \subsection{Compiled plan contract}
\subsection{Compiled Plan Contract}
\label{sec:design:contract}

The solution for instance $(m,\eta)$ is a compiled deployment plan rather than a layer-route vector:
\begin{equation}
\mathsf{Plan}_{m,\eta}^{\star}=
\bigl(\rho^\star,\pi^\star,\mathcal H^\star,\mathcal M^\star,
T_{\mathrm{prefix}}^\star,\mathsf{VR}_{\rho^\star},
\pi_{\mathrm{full}}\bigr).
\label{eq:compiled-plan}
\end{equation}
$\pi^\star$ contains the primitive operations, producer bindings, and three resource orders that realize $\rho^\star$. $\mathcal H^\star$ and $\mathcal M^\star$ contain the required sender hidden states and resident projection modules. The remaining fields store the latency, validation record, and full-recompute fallback. The strategy table maps $(m,\eta)$ to the compiled plan. Entries may share $\rho^\star$ and $\mathsf{VR}_{\rho^\star}$ while using different schedules.

Retention eligibility is fixed before sender prefill. For the known model pair $m$, let $\mathcal P_{\mathrm{elig}}(m)$ be the set of compiled plans that runtime may select across eligible resource regimes. The compiler installs
\begin{equation}
\begin{aligned}
  \mathcal H^{\mathrm{keep}}&={\textstyle\bigcup_{P\in\mathcal P_{\mathrm{elig}}(m)}}\mathcal H(P),\\
  \mathcal M^{\mathrm{keep}}&={\textstyle\bigcup_{P\in\mathcal P_{\mathrm{elig}}(m)}}\mathcal M(P).
\end{aligned}
  \label{eq:retention-envelope}
\end{equation}
The controller reserves these assets during sender execution. If either union exceeds its budget, it narrows the eligible regime set or commits to one plan before prefill. This preserves adaptation during KV cache migration without requiring the sender to retain assets for unrelated receiver models.

At migration time, \solution verifies that the model, retained state, numerical protocol, and validation record match the compiled plan before dispatch. The executor starts an operation after its inputs and assigned resource are ready, then releases receiver decode when $z$ completes. The runtime never combines individually screened choices into an unvalidated construction plan.

\section{Implementation}
\label{sec:implementation}

\begin{figure}[tp]
    \centering
    \includegraphics[width=\columnwidth]{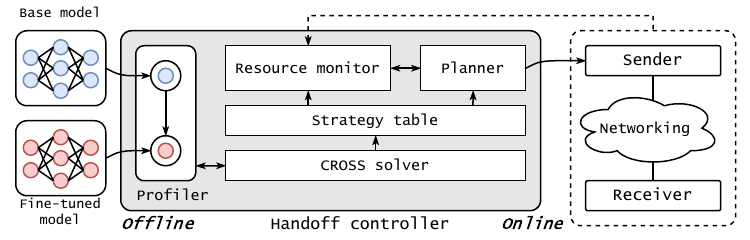}
    \caption{\solution profiles and validates complete construction plans offline, then selects an optimized execution plan.}
    \vspace{-0.1in}
    \label{fig:implementation:controller}
\end{figure}

We implement \solution as a Python controller with vLLM~\cite{kwon2023efficient}. Its offline phase contains the primitive profiler with validator, CROSS solver, a store for validation strategies, and the plan compiler. Its online phase contains the resource monitor, strategy-table lookup, and executor (Figure~\ref{fig:implementation:controller}).

For each model pair, the profiler records the KV cache construction choice, physical placement, provenance, operation time, payload size, memory cost, and single-layer $\mathsf{SP}/\mathsf{RP}$ screening results. CROSS emits promising complete execution plans under the measured compute and network regime and passes them to the profiler. The profiler then executes each plan end to end in the real implementation: a pass stores $\mathsf{VR}_\rho$ and tightens the validated incumbent, while a failure adds Eq.~\eqref{eq:cross-no-good}. In both cases, search continues while the frontier can beat the incumbent. Each validation record is keyed by model-pair version, the route vector, and numerical protocol. Execution plans reuse a validation result only when their route vector and numerical protocol match. Offline profiling of the 70B model pair completes within about 20 minutes.

The compiler emits Eq.~\eqref{eq:compiled-plan} only for validated construction plans and installs Eq.~\eqref{eq:retention-envelope} for the known model pair before sender prefill. During migration, the monitor maps sender load, receiver load, and bandwidth to a profiled regime. \solution checks the retained state, validation record, and model version, then dispatches operations as their inputs and resources become ready.

\begin{figure*}[t]
    \centering
    \includegraphics[width=0.60\textwidth]{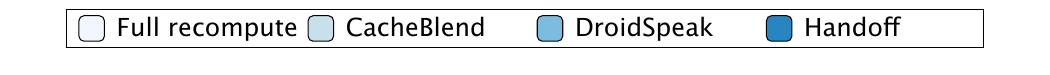}\par
    % \vspace{0.35em}
    \includegraphics[width=0.4\textwidth]{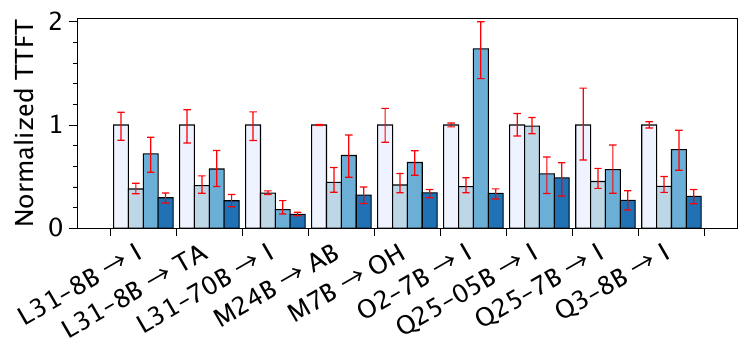}\hspace{0.04\textwidth}
    \includegraphics[width=0.4\textwidth]{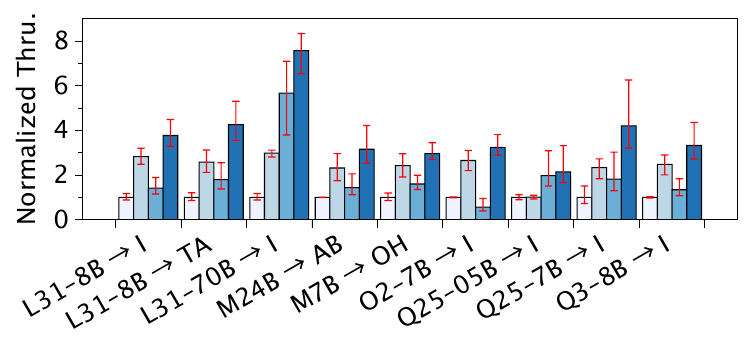}
    % \vspace{-0.1in}
    \caption{TTFT and throughput across model pairs at 100\,Gbps, normalized to full recompute. Lower TTFT and higher throughput are better.}
    % \vspace{-0.1in}
    \label{fig:evaluation:100g}
\end{figure*}

\section{Evaluation}
\label{sec:evaluation}

We evaluate \solution across five aspects: performance across nine model pairs, sensitivity to network bandwidth, task quality preservation, projection memory overhead, and an ablation study of sender-side KV projection.

\begin{figure*}[t]
    \centering
    \includegraphics[width=0.246\textwidth]{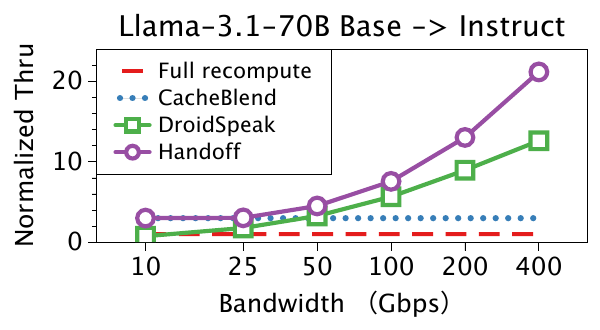}\hfill
    \includegraphics[width=0.246\textwidth]{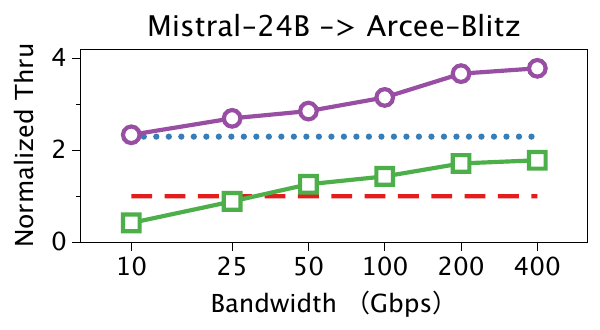}\hfill
    \includegraphics[width=0.246\textwidth]{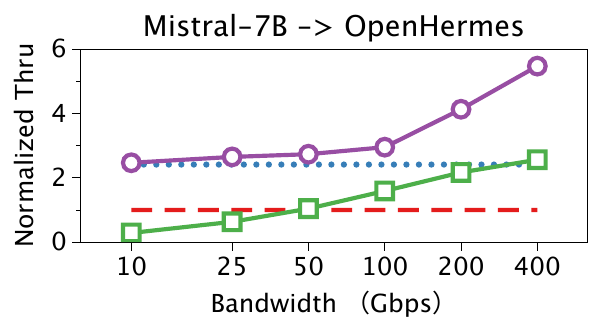}\hfill
    \includegraphics[width=0.246\textwidth]{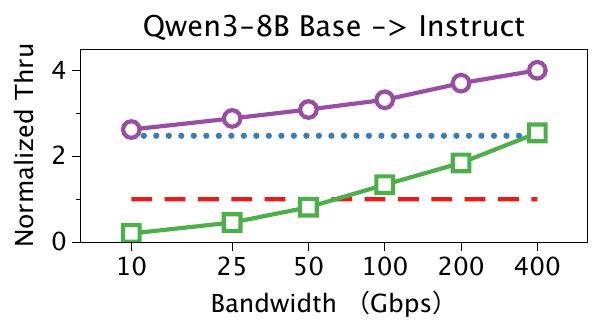}\par
    \vspace{0.15em}
    \includegraphics[width=0.246\textwidth]{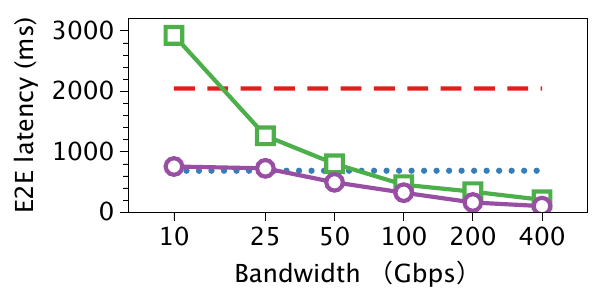}\hfill
    \includegraphics[width=0.246\textwidth]{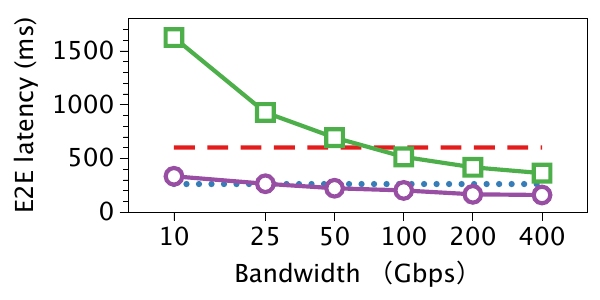}\hfill
    \includegraphics[width=0.246\textwidth]{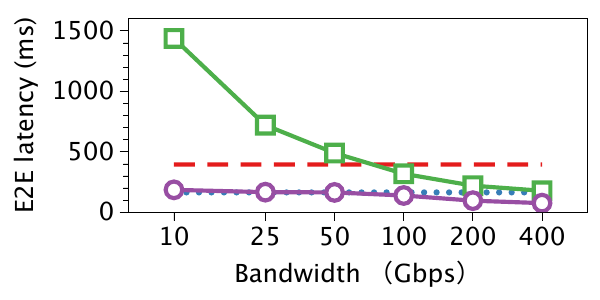}\hfill
    \includegraphics[width=0.246\textwidth]{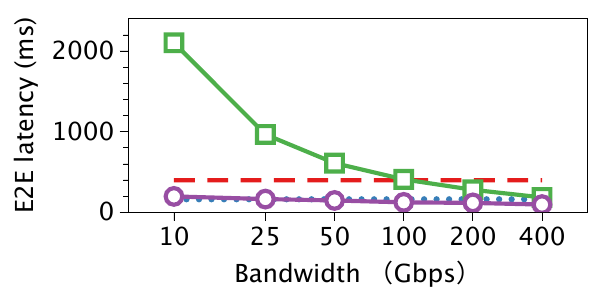}\par
    \caption{Normalized throughput and E2E latency for four model pairs from 10 to 400\,Gbps. Higher throughput and lower E2E latency are better.}
    \vspace{-0.1in}
    \label{fig:evaluation:network}
\end{figure*}

\subsection{Evaluation Configuration}
\label{sec:evaluation:configuration}

\subsubsection{Cluster configurations}

Our testbed comprises two servers with Intel Xeon Platinum 8358P processors. Each server provides 128 hardware threads and 2~TB of memory. The two servers contain 16 NVIDIA A100-SXM4-80GB GPUs in total and are connected by a link rated at up to 400\,Gbps. Each model-pair profile places the sender and receiver on distinct GPUs, and both model paths execute in BF16 with vLLM continuous batching. We repeat each workload run 64 times. 

To evaluate communication sensitivity, we run the system under controlled bandwidth settings of 10, 25, 50, 100, 200, and 400\,Gbps. Every latency and throughput point is measured directly at its corresponding setting and covers GPU execution and network transfer. Normalized panels divide each measured value by Full recompute for the same model pair and setting. Unless stated otherwise, GPUs run at native speed.

\subsubsection{Models}

We evaluate nine sender--receiver pairs from four model families: three Llama-3.1 pairs~\cite{grattafiori2024llama}, two Mistral pairs, one OLMo-2 pair~\cite{olmo20242}, two Qwen2.5 pairs, and one Qwen3 pair~\cite{yang2025qwen3}. The pairs cover model sizes from 0.5B to 70B parameters and include both base-to-instruction and instruction-to-specialist transitions. We use $K_{\mathrm{seg}}=2$ for every pair except Q25-05B $\to$ I, which uses $K_{\mathrm{seg}}=1$. Table~\ref{tab:evaluation:model-pairs} defines the abbreviations used in the evaluation.

\begin{table}[!t]
    \caption{Model-pair abbreviations used in the evaluation.}
    \label{tab:evaluation:model-pairs}
    \centering
    \footnotesize
    \renewcommand{\arraystretch}{1.08}
    \begin{tabular*}{\columnwidth}{@{\extracolsep{\fill}}lll@{}}
        \toprule
        \textbf{Abbreviation} & \textbf{sender model} & \textbf{receiver model} \\
        \midrule
        L31-8B $\to$ I    & Llama-3.1-8B Base     & Instruct \\
        L31-8B $\to$ TA   & Llama-3.1-8B Base     & ToolACE~\cite{liu2409toolace} \\
        L31-70B $\to$ I   & Llama-3.1-70B Base    & Instruct \\
        M24B $\to$ AB     & Mistral-Small-24B-Instruct & Arcee-Blitz \\
        M7B $\to$ OH      & Mistral-7B~\cite{jiang2023mistral} & OpenHermes \\
        O2-7B $\to$ I     & OLMo2-7B Base          & Instruct \\
        Q25-05B $\to$ I   & Qwen2.5-0.5B Base      & Instruct \\
        Q25-7B $\to$ I    & Qwen2.5-7B Base        & Instruct \\
        Q3-8B $\to$ I     & Qwen3-8B Base          & Instruct \\
        \bottomrule
    \end{tabular*}
\end{table}

\subsubsection{Datasets}

The workload contains prompts from GSM8K~\cite{cobbe2021training}, MATH-500~\cite{lightman2024let}, a 500-problem subset of MATH~\cite{hendrycks2021measuring}, and LongBench~\cite{bai2024longbench}. The LongBench subset covers question answering and summarization tasks, including HotpotQA~\cite{yang2018hotpotqa}, MultiFieldQA~\cite{bai2024longbench}, NarrativeQA~\cite{kocisky2018narrativeqa}, GovReport~\cite{huang2021efficient}, and MultiNews~\cite{fabbri2019multi}. The quality study also includes 2WikiMultiHopQA~\cite{ho2020constructing} and LongBench code completion~\cite{liu2023repobench,guo2023longcoder}. We pool 5\% of examples from each dataset into a single profiling set $D_{\mathrm{prof}}$ for single-layer screening and paired complete-plan validation against Full recompute ($\epsilon=2\%$). CROSS compiles one plan per $(m,\eta)$ from $D_{\mathrm{prof}}$ and reuses it across all datasets. Figure~\ref{fig:evaluation:accuracy} evaluates that shared plan on the remaining 95\% of examples in each dataset.

\subsubsection{Metrics}

\textbf{TTFT.} Time from sender decode completion to the receiver's first output token, measured directly and normalized to Full recompute. Lower is better.

\textbf{E2E latency.} Time from online plan selection for KV cache migration until the receiver's prefix KV cache is ready for decode, including sender and receiver computation, network transfer, and critical-path synchronization, reported in milliseconds. Lower is better.

\textbf{Throughput.} Completed migrations per second measured under sustained full load, normalized to Full recompute under the same setting. Higher is better.

\textbf{Quality.} We use task-native accuracy, F1, ROUGE-L, or code similarity to measure retention relative to Full recompute. For each model-pair/dataset case, we report the arithmetic mean of the per-sample scores.

\subsubsection{Baselines}

\textbf{Full recompute} rebuilds the complete receiver KV cache and is our normalization reference. \textbf{Direct reuse} transfers sender KV without repair and is used only as a quality diagnostic. \textbf{CacheBlend} selectively repairs cached KV state assuming it is already resident on the receiver, without cross-node network transfer, serving as a bandwidth-invariant local reference~\cite{yao2025cacheblend}. \textbf{DroidSpeak} reuses profile-admitted layer KV states and recomputes critical layer groups on the receiver~\cite{liu2026droidspeak}.

\subsection{Evaluating Performance Improvements}

Figure~\ref{fig:evaluation:100g} shows that at 100\,Gbps with native GPU execution, \solution reduces TTFT by 51.2\% to 86.7\% across the nine model pairs. Error bars indicate 95\% confidence intervals. Its measured throughput is $2.1$--$7.6\times$ that of Full recompute, the highest on every pair. On O2-7B $\to$ I, large MHA KV payloads push DroidSpeak past Full recompute, whereas \solution reduces TTFT by 80.7\% relative to DroidSpeak.

To test bandwidth sensitivity, we measure all methods from 10 to 400\,Gbps at native GPU speed. Figure~\ref{fig:evaluation:network} reports normalized throughput and E2E latency in milliseconds for four model pairs at each bandwidth. \solution achieves the best performance across most bandwidth settings, with its largest advantage over DroidSpeak at 10\,Gbps. On L31-70B, full recomputation for 2.7K-token prefixes takes about 2\,s across 80 layers with four-GPU tensor-parallel synchronization. Because GQA keeps KV states small, \solution reaches about $21\times$ throughput at 400\,Gbps.

\subsection{Quality Preservation}
\label{sec:evaluation:quality}

\begin{figure*}[t]
    \centering
    \includegraphics[width=0.70\textwidth]{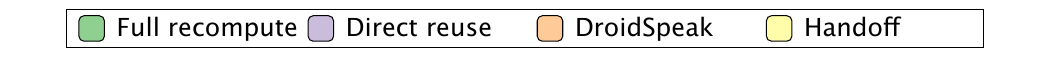}\par
    \vspace{0.35em}
    \includegraphics[width=0.325\textwidth]{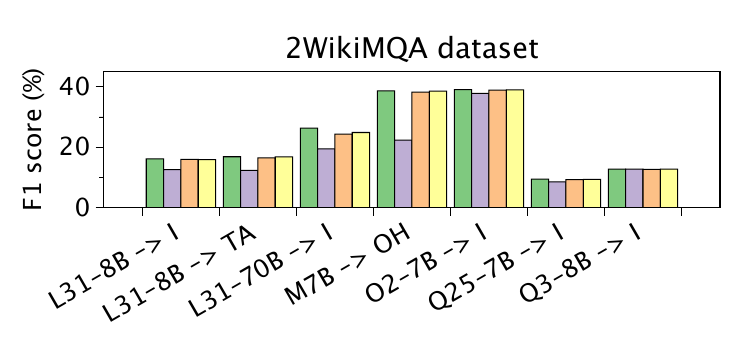}\hfill
    \includegraphics[width=0.325\textwidth]{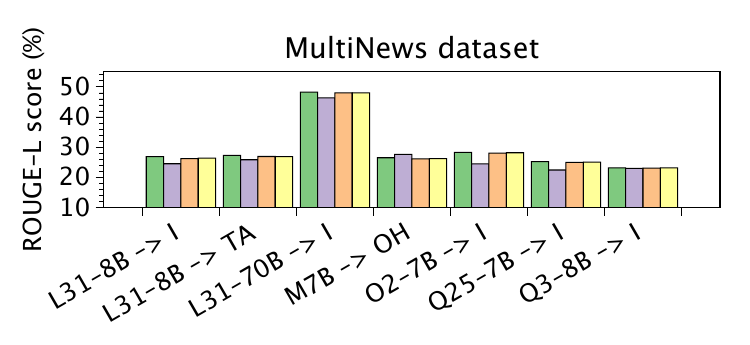}\hfill
    \includegraphics[width=0.325\textwidth]{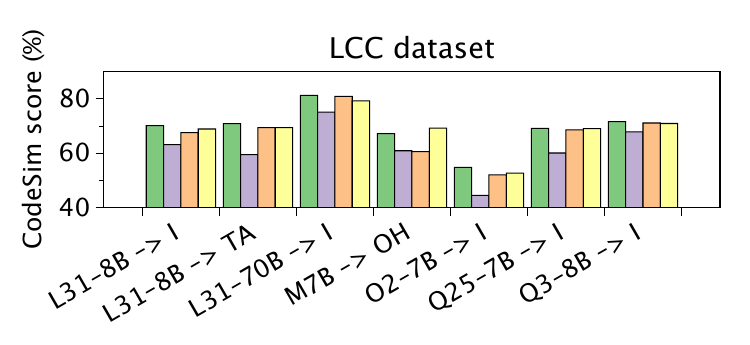}
    \caption{Task-quality evaluation on seven model pairs and 3 datasets. \solution loses at most 2.1\% absolute task score vs. Full recompute (higher is better).}
    \vspace{-0.15in}
    \label{fig:evaluation:accuracy}
\end{figure*}

Due to space limits, Figure~\ref{fig:evaluation:accuracy} reports task quality for seven model pairs on three datasets. The remaining two pairs show similar results. \solution stays closest to full recompute across most cases, with at most 2.1\% absolute task-score loss, and matches or exceeds DroidSpeak in 17 cases. By contrast, direct reuse suffers score drops because copying KV states across models without validation does not reliably preserve receiver behavior.

\begin{figure}[t]
    \centering
    \includegraphics[width=0.8\columnwidth]{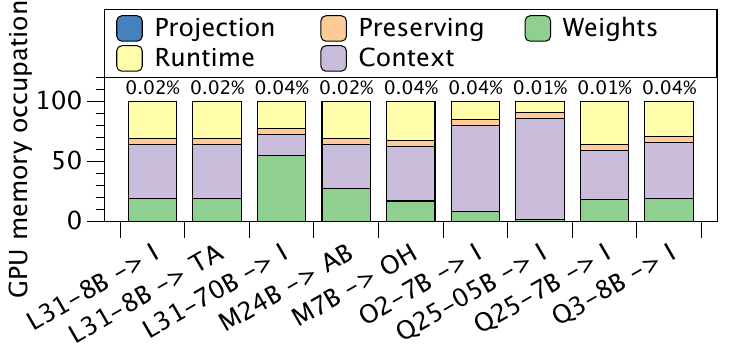}
    \caption{GPU memory use with BF16 parameters and 32 concurrent 4K-token requests, normalized to A100-80GB capacity. KV projection weights use at most 0.04\% of GPU memory.}
    \vspace{-0.1in}
    \label{fig:evaluation:memory}
\end{figure}

\subsection{KV Projection Memory Overhead}

Figure~\ref{fig:evaluation:memory} measures KV projection's incremental cost after deployment by decomposing GPU capacity into model weights, request context, preserving space, runtime space, and receiver KV projection weights stored on the sender. Runtime space includes normal inference activations, temporary projection buffers, and retained hidden states, which are reclaimed incrementally during migration as each layer's KV cache is reconstructed, avoiding persistent memory overhead. With BF16 parameters and 32 concurrent 4K-token requests, KV projection weights consume at most 0.04\% of memory. L31-70B uses four GPUs, M24B and O2-7B use two, and every other pair uses one. O2-7B needs a second GPU because MHA stores KV state per head, increasing context memory over GQA~\cite{ainslie2023gqa}.

\subsection{Ablation Study}

\begin{figure}[t]
    \centering
    \includegraphics[width=0.75\columnwidth]{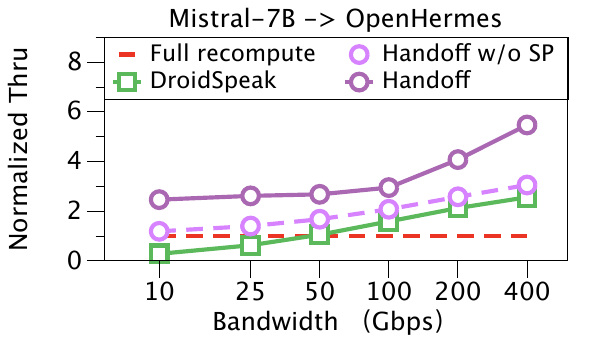}
    \caption{Sender-side KV projection ($\mathsf{SP}$) improves throughput for Mistral-7B $\to$ OpenHermes across network bandwidths.}
    \vspace{-0.15in}
    \label{fig:evaluation:ablation}
\end{figure}

We compare \solution with \solution w/o SP, which disables sender-side KV projection ($\mathsf{SP}$) while retaining $\mathsf{DR}$, $\mathsf{RP}$, $\mathsf{CR}$, and CROSS scheduling. Due to space limits, Figure~\ref{fig:evaluation:ablation} reports only Mistral-7B $\to$ OpenHermes; the other model pairs behave similarly. Across network bandwidths, \solution w/o SP reaches $1.2$--$3.1\times$ normalized throughput and outperforms DroidSpeak by $1.2$--$4.2\times$ via receiver-side routes and CROSS scheduling. Adding $\mathsf{SP}$ offloads KV construction to the sender GPU and raises normalized throughput to $2.5$--$5.5\times$.

\section{Related Work}
\label{sec:related}

\textbf{Cross-model cache reuse.} Some systems change model training so their caches match. ICaRus freezes a shared cache-producing encoder during fine-tuning~\cite{woo2026icarus}. Activated low-rank adaptation (LoRA) delays adapter activation, which preserves reusable base-model prefix blocks~\cite{greenewald2025activated}. Other systems adapt state after training. Cache-to-Cache trains projection and fusion modules~\cite{fu2026c2c}. DroidSpeak first uses single-layer experiments to identify sensitive layers, then restricts deployment choices to contiguous recomputation groups and profiles each complete group configuration end to end~\cite{liu2026droidspeak}. This restriction makes exhaustive configuration profiling quadratic in layer count. \solution works with direct reuse, KV projection, and continuous full-layer recomputation. KV projection has sender- and receiver-side realizations, so \solution uses optimizer-guided lazy validation rather than assuming per-layer composability or enumerating the richer space.

\textbf{KV cache recomputation and movement.} CacheBlend selectively recomputes tokens when fusing cached RAG chunks and overlaps that work with cache loading~\cite{yao2025cacheblend}. KVPR splits CPU-to-GPU traffic between activation transfer and KV recomputation~\cite{jiang2025kvpr}. CacheGen compresses and streams KV state to reduce transfer delay~\cite{liu2024cachegen}. These methods optimize compute or transfer within one model. \solution faces the same resource trade-off plus cross-model compatibility. PagedAttention and RadixAttention manage KV memory and prefix reuse~\cite{kwon2023efficient,zheng2024sglang}. Mooncake and P/D-Serve move KV state across serving instances~\cite{qin2024mooncake,jin2024p}. These substrates can move or manage a cache only after the consumer can interpret it. \solution supplies receiver-compatible layer KV states and validates their complete provenance composition.

\section{Discussion}
\label{sec:discussion}

\noindent\textbf{Migration may not remain feasible under abrupt changes.} Large resource fluctuations can invalidate CROSS's plan, while substantial demand shifts may severely reduce plan effectiveness. In either case, the direct remedy is to recompute the strategy. Efficient online adaptation remains future work.

\noindent\textbf{The planning abstraction can extend to unrelated base models.} Our evaluation covers same-family model pairs with well-defined layer correspondence and KV projections. Cache-to-Cache shows that learned translation modules can bridge different base models~\cite{fu2026c2c}; supporting this setting requires adding translation as another route with its compute, resident state, and complete-plan validation, which we leave to future work.

\section{Conclusion}~\label{sec:conclusion}

Cross-model serving shares the same prefix, but KV caches cannot be reused directly across different LLMs. State-of-the-art migration repairs this on the receiver, leaving the sender GPU idle. \solution brings sender compute into the plan via CROSS to co-optimize compute and network for fast KV cache migration across multi-LLM agents. For each layer, CROSS chooses a migration route, decides where projection runs, and schedules computation and communication along that route. \solution profiles and validates complete construction plans end to end before deployment. Real-world evaluations on a 16-GPU cluster show that, at 100\,Gbps, \solution reduces TTFT by up to 80.7\% relative to state-of-the-art methods across nine model pairs, with minimal memory overhead while preserving inference quality.

\bibliographystyle{IEEEtran}
\bibliography{ref}

\end{document}